\documentclass[preprint,12pt]{elsarticle}
\usepackage[utf8]{inputenc}
\usepackage{amsmath,amssymb,amsthm,bm}
\usepackage{graphicx}
\usepackage[hidelinks]{hyperref}
\usepackage{booktabs}
\newtheorem{theorem}{Theorem}
\newtheorem{lemma}{Lemma}
\newtheorem{proposition}{Proposition}
\theoremstyle{remark}
\newcommand{\ket}[1]{|#1\rangle}
\newcommand{\bra}[1]{\langle #1|}
\newcommand{\E}{\mathbb{E}}

\journal{Physics Letters A}
\begin{document}
\begin{frontmatter}
\title{Quantum learning with adaptive single-qubit measurements: optimal certification of W-state coherence}
\author[1,2]{Sinan Bugu\corref{cor1}}
\ead{sbugu@ncsu.edu}
\cortext[cor1]{Corresponding author}
\affiliation[1]{organization={Department of Physics and Astronomy, North Carolina State University},
  city={Raleigh}, postcode={27695}, state={North Carolina}, country={USA}}
\affiliation[2]{organization={BuQuLab Research Laboratory},
  city={Winston-Salem}, postcode={27104}, state={North Carolina}, country={USA}}

\begin{abstract}
We study a quantum learning task, certifying a property of an unknown state from measurements on its copies: how well can single-qubit measurements certify that $N$ qubits hold the coherence of a $W$ state (the single-excitation Dicke state), $\rho_1=c\ket{W_N}\bra{W_N}+(1-c)D_1$, rather than any incoherent state? Each qubit is measured once, and its basis may be chosen from the outcomes already seen. The figure of merit is the Chernoff exponent per prepared state against the worst incoherent state. For measurements in equatorial bases, every incoherent state produces uniformly random outcomes, and the likelihood ratio depends only on the modulus of a planar random walk built from the outcomes. Using this representation we prove that the optimal adaptive equatorial exponent converges, as $N\to\infty$, to the limiting exponent of measuring every qubit in the $X$ basis and counting outcomes, $C_{X,\infty}(c)=-\ln\min_s\E[(1-c+cG^2)^s]$ with $G$ standard normal, which equals $0.2297$ at $c=1$. At finite $N$ we find three exceptions. For odd $N$ near $c=1$ feedback more than doubles the exponent at $N=3$ and still gains $31\%$ at $N=13$; a sign-feedback rule gains a few percent when readout errors are asymmetric, and tilted bases with a $Z$ record gain about $32\%$ at $N=64$ in the ideal case but nothing detectable under realistic noise. At $c=1$ a collective measurement attains $\ln N$, while the optimal equatorial exponent converges to $0.2297$.
\end{abstract}

\begin{keyword}
quantum learning theory \sep quantum state certification \sep property testing \sep W state \sep Chernoff exponent \sep adaptive measurements
\end{keyword}
\end{frontmatter}

\section{Introduction}

Certifying that a prepared multiqubit state has a given property, from as few copies and with measurements as simple as possible, is a basic task of quantum learning theory \cite{MontanarodeWolf2016,AnshuArunachalam2024,Eisert2020,KlieschRoth2021}. Its cost depends strongly on which measurements are allowed. Full tomography needs a number of copies that grows with the Hilbert-space dimension \cite{Haah2017,ODonnellWright2016}, while shadow tomography and classical shadows predict many properties from far fewer \cite{Aaronson2020,HuangKuengPreskill2020}. For certification against a fixed target, measurements that act jointly on several copies can beat single-copy measurements \cite{Badescu2019,Bubeck2020,InstanceOpt2026}, and quantum memory gives exponential advantages for some learning tasks \cite{Chen2021,Huang2022,CVlearning2026}. Lower bounds for single-copy measurements \cite{LoweNayak2025} and protocols that certify almost all states with a few single-qubit measurements \cite{Huang2025,TwoBases2026} make the single-copy, local setting the relevant one for experiments. Closely related questions are studied in quantum hypothesis testing, including its sample complexity \cite{Cheng2025}, sequential tests \cite{Sequential2026} and composite hypotheses \cite{Berta2021,Mosonyi2022,Composite2025}.

The $W$ state \cite{Dur2000} is the single-excitation Dicke state \cite{Dicke1954}. It has been prepared with trapped ions \cite{Haffner2005} and superconducting qubits \cite{Neeley2010}. With photons, a three-qubit $W$-class state has been obtained by projecting a four-photon Dicke state \cite{Kiesel2007}, and atomic ensembles have been driven into Dicke-like states \cite{Lucke2014}. $W$ and Dicke states have also been prepared by deterministic circuits \cite{Bartschi2019}, by fusion of smaller $W$ states \cite{Bugu2013} and with measurement-based feedback \cite{FeedbackDicke2025}. Its entanglement persists in its subsystems \cite{DickeSub2025}, and its multipartite entanglement can be detected with collective spin observables or local measurements \cite{Toth2007,Lucke2014,Detecting2026}. Fidelity estimation and verification with local measurements have been developed for general states \cite{FlammiaLiu2011,daSilva2011,Pallister2018,ZhuHayashi2019,TakeuchiMorimae2018} and for $W$ and Dicke states \cite{Liu2019,Li2021}, also with quantum memory \cite{Memory2025} and with imperfect measurements \cite{Imperfect2026}.

The property studied here is coherence between the excitation positions \cite{Baumgratz2014,Streltsov2017,WinterYang2016}: an incoherent mixture of the $N$ single-excitation basis states has the same excitation statistics as $\ket{W_N}$ and none of its interference. Coherence can be witnessed and quantified with simple measurements.  In earlier work we certified $W$-state coherence from the histogram of $X$-basis outcome counts \cite{BuguAQE}, using the Chernoff exponent as the figure of merit, as we did for qubit readout \cite{BuguPRApplied2026,BuguExact2026}. That protocol is anonymous: it uses the number of $+1$ outcomes and nothing about which qubit produced which outcome.

Discrimination with local measurements has a long history. Orthogonal multipartite states can sometimes be told apart locally \cite{Walgate2000}; local measurements on many copies reach or approach the global Chernoff bound for some pairs of states \cite{Acin2005,Calsamiglia2010,Higgins2011,MatthewsWinter2009}, while data-hiding states show that they can also fail badly \cite{MatthewsWehnerWinter2009}. Testing a pure state against an unknown or completely mixed state with local operations and classical communication has been analyzed in the bipartite setting \cite{Nathanson2010,OwariHayashi2011,HayashiOwari2015,ChengWinterYu2021}.

The question here is whether more measurement control helps. If the experimenter records which qubit gave which outcome and chooses each measurement basis from the outcomes already seen, can the Chernoff exponent against the worst incoherent state exceed that of $X$-basis counting? Mid-circuit measurement with classical feedforward makes such protocols available on superconducting \cite{Corcoles2021,Baumer2024} and atomic \cite{MidCircuit2026} processors, so the answer bears on how certification experiments should be designed.

We find that for measurements in the equatorial plane of the Bloch sphere the answer is no in the limit of many qubits (Theorem~\ref{thm:main}). The proof rests on an exact representation of every adaptive equatorial protocol as a planar random walk whose steps the experimenter can steer (Fig.~\ref{fig:schematic}), and on a concavity property of the resulting value function. At finite $N$, feedback does help for odd $N$ when $c$ is close to one (Fig.~\ref{fig:policy}), and a simple sign-feedback rule helps when readout errors are asymmetric. Bases outside the equator can do better than $X$ counting in the ideal case, and a collective measurement does much better. Sections~\ref{sec:finite}--\ref{sec:beyond} quantify these exceptions.

\section{Setting}
\label{sec:setting}

The alternative hypothesis is
\begin{equation}
\begin{gathered}\rho_1=c\,\ket{W_N}\bra{W_N}+(1-c)\,D_1,\\ \ket{W_N}=\frac{1}{\sqrt N}\sum_{j=1}^N\ket{1_j},\qquad D_1=\frac1N\sum_{j=1}^N\ket{1_j}\bra{1_j},\end{gathered}
\end{equation}
with $\ket{1_j}$ the basis state with the excitation on qubit $j$ and $0<c\le1$. The null hypothesis is the set of all incoherent states, i.e. states diagonal in the computational basis. The experimenter receives independent copies of an unknown state and measures each copy with a protocol of the following kind: the qubits are measured one at a time, each once, by a projective measurement whose basis may depend on all earlier outcomes of the same copy. We call such a protocol adaptive. For a fixed protocol, let $P_1$ be the outcome distribution under $\rho_1$ and $P_\sigma$ under an incoherent state $\sigma$. The per-copy Chernoff exponent against the worst incoherent state is
\begin{equation}
C=\inf_\sigma\Big[-\ln\min_{0\le s\le1}\sum_x P_1(x)^s P_\sigma(x)^{1-s}\Big].
\label{eq:chernoff}
\end{equation}
It governs the decay of the Bayesian error probability with the number of copies \cite{Chernoff1952,CoverThomas2006}; its quantum counterpart is the quantum Chernoff bound \cite{Audenaert2007,NussbaumSzkola2009}, and the asymmetric (Stein) exponent is the relative entropy \cite{HiaiPetz1991,OgawaNagaoka2000}. An equatorial measurement on qubit $j$ projects onto $\ket{\pm_{\phi_j}}=(\ket0\pm e^{i\phi_j}\ket1)/\sqrt2$ with outcome $\epsilon_j=\pm1$; $X$-basis counting is the case $\phi_j=0$ for all $j$.

\section{Equatorial protocols as a steered random walk}
\label{sec:representation}

\begin{proposition}[Representation]
\label{prop:rep}
For any adaptive equatorial protocol and any outcome string $x=(\epsilon_1,\dots,\epsilon_N)$,
\begin{equation}
\begin{gathered}P_\sigma(x)=2^{-N}\ \text{for every incoherent }\sigma,\qquad P_1(x)=2^{-N}\big[1-c+c\,|M_N|^2\big],\\ M_N=\frac{1}{\sqrt N}\sum_{j=1}^N\epsilon_j e^{-i\phi_j},\end{gathered}
\label{eq:rep}
\end{equation}
where $\phi_j$ is the phase chosen for qubit $j$ on the branch $x$.
\end{proposition}
\begin{proof}
On a fixed branch the protocol applies the product projector onto $\bigotimes_j\ket{\epsilon_j}_{\phi_j}$. Every computational basis state has squared overlap $2^{-N}$ with this product vector, which gives the first statement. The overlap with $\ket{1_j}$ is $2^{-N/2}\epsilon_je^{-i\phi_j}$; summing over $j$ gives $|\langle W_N|x\rangle|^2=2^{-N}|M_N|^2$, and $D_1$ contributes $2^{-N}$.
\end{proof}

\begin{figure}[t]
\centering
\includegraphics[width=\textwidth]{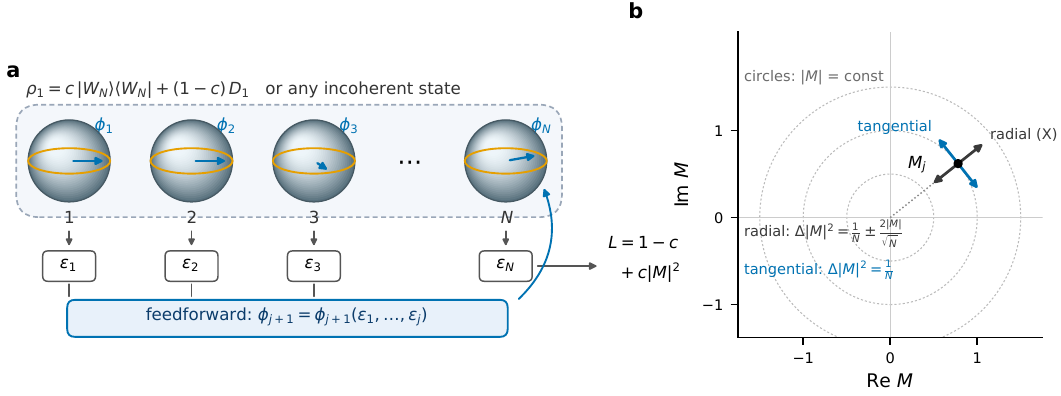}
\caption{Adaptive equatorial certification. (a) Each qubit of a copy is measured once in the equatorial basis with phase $\phi_j$, which may depend on the outcomes $\epsilon_1,\dots,\epsilon_{j-1}$ of the same copy. The likelihood ratio of the outcome record is $L=1-c+c|M|^2$ [Eq.~\eqref{eq:rep}]. (b) The running sum $M_j$ in the complex plane. A step along $M_j$ (radial, the only option for $X$-basis counting) changes $|M|^2$ by $1/N\pm2|M|/\sqrt N$; a perpendicular step changes it by $1/N$.}
\label{fig:schematic}
\end{figure}

Under the null hypothesis the outcomes are therefore independent fair signs, whatever the protocol does. The protocol chooses the direction $e^{-i\phi_j}$ of the next step of the walk $M_j=N^{-1/2}\sum_{i\le j}\epsilon_ie^{-i\phi_i}$ (Fig.~\ref{fig:schematic}b), and the likelihood ratio $L=P_1/P_\sigma=1-c+c|M_N|^2$ depends only on where the walk ends. Since every incoherent state gives the same distribution, the infimum in Eq.~\eqref{eq:chernoff} is trivial and $C=-\ln\min_s Q(s)$ with $Q(s)=\E_0[L^s]$. We checked Eq.~\eqref{eq:rep} against direct density-matrix calculations for $N=2,\dots,7$ and random adaptive policies; the largest deviation was $3\times10^{-16}$.

A step along $M_j$ (radial) changes $|M|^2$ by $1/N\pm2|M|/\sqrt N$; a step perpendicular to it (tangential) changes $|M|^2$ by $1/N$ only. $X$-basis counting makes every step radial. Since $L\mapsto L^s$ is concave, spreading $|M_N|$ lowers $Q(s)$, which favors radial steps, but whether this holds for the whole sequence of steps is not obvious, because a tangential step changes the radius at which later steps are taken.

\section{Main result}
\label{sec:main}

Let $G$ be a standard normal variable and define
\begin{equation}
q_\infty(s)=\E\big[(1-c+cG^2)^s\big],\qquad C_{X,\infty}(c)=-\ln\min_{0\le s\le1}q_\infty(s).
\end{equation}
For $X$-basis counting $M_N=(N-2k)/\sqrt N$ with $k$ binomial, so $M_N\to G$ in distribution and the $X$-count exponent tends to $C_{X,\infty}(c)$. Numerically $C_{X,\infty}=0.2297$, $0.1544$ and $0.0929$ for $c=1$, $0.9$ and $0.73$.

\begin{theorem}
\label{thm:main}
For every $c\in(0,1]$, the Chernoff exponent of the best adaptive equatorial protocol on $N$ qubits satisfies $\limsup_{N\to\infty}\sup C_N\le C_{X,\infty}(c)$, and $X$-basis counting attains this limit.
\end{theorem}

The proof is in Appendix~\ref{app:proof}. Its core is a concavity property. Fix $s\in(0,1)$ and let $u(\tau,r)=\E\,\psi(r+\sqrt\tau G)$ with $\psi(\rho)=(1-c+c\rho^2)^s$; $u$ is the expected value of $L^s$ when the walk is at radius $r$ and the remaining steps, of total variance $\tau$, are all radial.

\begin{lemma}
\label{lem:concave}
For $\tau>0$ the function $x\mapsto u(\tau,\sqrt x)$ is concave on $x\ge0$. Equivalently, $\partial_r^2u\le r^{-1}\partial_ru$.
\end{lemma}
\begin{proof}
Write, using the Bernstein representation of $y\mapsto y^s$ \cite{Schilling2012}, $y^s=\tfrac{s}{\Gamma(1-s)}\int_0^\infty(1-e^{-\lambda y})\lambda^{-s-1}d\lambda$ for $y\ge0$, set $y=1-c+c\rho^2$ with $\rho=\sqrt x+\sqrt\tau G$, and use
$\E\,e^{-\lambda c(\sqrt x+\sqrt\tau G)^2}=(1+2\lambda c\tau)^{-1/2}\exp[-\lambda cx/(1+2\lambda c\tau)]$, which is convex in $x$. Each term $\E[1-e^{-\lambda y}]$ is then concave in $x$, and so is the positive mixture. With $u(\tau,r)=g(r^2)$ one has $\partial_r^2u-r^{-1}\partial_ru=4r^2g''(r^2)\le0$.
\end{proof}

A step of the walk in direction at angle $\theta$ to $M_j$ changes the expected value of $u$ by $\frac{1}{2N}[\cos^2\theta\,\partial_r^2u+\sin^2\theta\,r^{-1}\partial_ru]$ to leading order, while the radial value function decreases by $\frac{1}{2N}\partial_r^2u$ per step. Lemma~\ref{lem:concave} says that the tangential part can only increase $\E[L^s]$, so it can only lower the exponent. The appendix turns this into a bound that holds at finite $N$ uniformly over policies, with error $O(N^{-1/2})$, and handles the optimization over $s$, including the case $s\to0$ at $c=1$ where $L$ can vanish. No diffusion limit is taken.

The theorem covers one projective measurement per qubit in an adaptively chosen equatorial basis. It also covers independent amplitude damping with probability $g$, phase flips with probability $p$ and symmetric readout flips with probability $e$, because these keep the form of Eq.~\eqref{eq:rep} with $c$ replaced by $c_{\rm eff}=(1-g)(1-2p)^2(1-2e)^2c$. Asymmetric readout errors and bases outside the equator are treated in Secs.~\ref{sec:asym} and \ref{sec:beyond}.

\section{Finite numbers of qubits}
\label{sec:finite}

For finite $N$ we estimated the best adaptive equatorial protocol with a grid dynamic program on the radius $|M|$, using the rotation symmetry of Eq.~\eqref{eq:rep}: the state of the recursion is $|M_j|$ and the action is the cosine of the angle between the next step and $M_j$. The radius grid has spacing $1/(K\sqrt N)$, so radial steps land on grid points and the recursion reproduces the exact $X$-count exponent; we used $K=20$ and $60$ and a 21-point action grid (Appendix~\ref{app:numerics}).

For $N=8$, $16$, $32$, $64$ and $128$ and $c\in\{0.5,0.73,0.9,1\}$ the grid estimate never departs from radial steps: the adaptive and $X$-count exponents agree to $10^{-14}$. Exact evaluation of the extracted policies over all $2^N$ outcome strings for $N=4$, $6$, $8$, $10$ and $12$ gives the same result. This is numerical evidence on the grids tested; we do not have a finite-$N$ proof.

\begin{figure}[t]
\centering
\includegraphics[width=\textwidth]{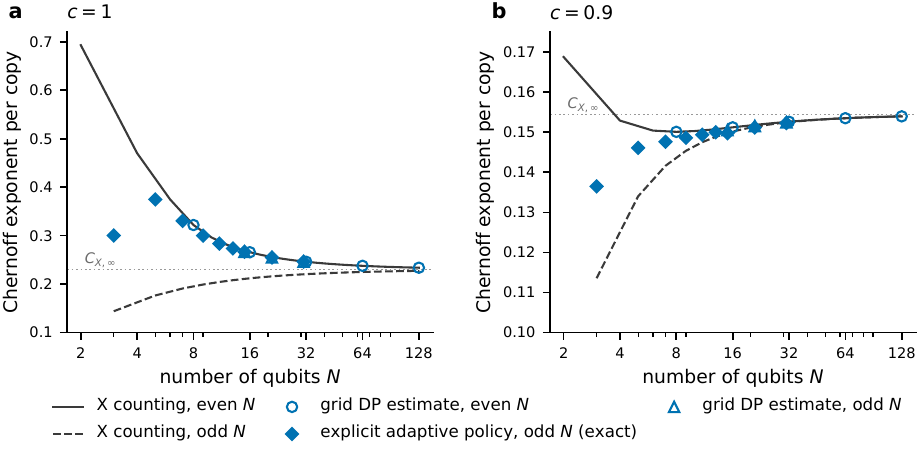}
\caption{Chernoff exponent per copy for $c=1$ (a) and $c=0.9$ (b). Lines: exact $X$-basis counting for even (solid) and odd (dashed) $N$. Open circles: grid dynamic-programming estimate of the best adaptive equatorial protocol, even $N$; they coincide with $X$ counting. Diamonds: exact exponents of explicit adaptive policies, odd $N$ (Table~\ref{tab:odd}; triangle feedback at $c=1$ for $N\ge5$). Triangles: grid estimate for odd $N\ge15$. Dotted line: the limit $C_{X,\infty}(c)$ of Theorem~\ref{thm:main}.}
\label{fig:finite}
\end{figure}

Odd $N$ behave differently when $c$ is close to one (Fig.~\ref{fig:finite}). With all phases equal to zero, $M_N=(N-2k)/\sqrt N$ cannot vanish for odd $N$, so $L\ge1-c+c/N$. Adaptive phases can steer the walk back to the origin, where $L=1-c$, and at $c=1$ the outcome becomes impossible under $\rho_1$. A simple policy does this, and we evaluate it exactly. We call it triangle feedback: the first qubit is measured with $\phi_1=0$, the second at $60^\circ$ to the first, and the third radially if $|M_2|=1/\sqrt N$ and tangentially if $|M_2|=\sqrt{3/N}$; all later steps are radial. After three qubits the unnormalized sum $\sqrt N M_3$ is exactly $0$ with probability $1/4$ and has modulus $2$ otherwise, and the remaining $N-3$ radial steps form a reflected random walk. For $N=9$ and $c=1$ the law of $9L$ under the null is $0,4,16,36,64$ with probabilities $(65,108,60,20,3)/256$. Table~\ref{tab:odd} lists the exponents of triangle feedback and, where it is better, of policies extracted from the grid dynamic program and evaluated exactly over all outcome strings. Each value is the exponent of a concrete protocol and so a lower bound on the adaptive optimum. At $N=3$ fixed phases $0,2\pi/3,4\pi/3$ already reach $C=\ln(4/3)$, twice the $X$-count value, and feedback raises the gain to $2.086$. At $c=1$ the gain falls from $2.12$ at $N=5$ to $1.31$ at $N=13$, and triangle feedback gives $1.265$, $1.180$ and $1.118$ at $N=15$, $21$ and $31$, within $0.1\%$ of the grid estimates. At $c=0.9$ the gain is below $1.1$ for the evaluated sizes $N=5,\dots,13$, and at $c=0.73$ no gain was detected for $N=7,\dots,13$. The asymptotic statement of Theorem~\ref{thm:main} is unaffected, since the gain disappears as $N$ grows.

\begin{table}[t]
\centering
\caption{Exponent of an explicit adaptive policy, evaluated exactly, divided by the $X$-count exponent, odd $N$. Row $c=1$: triangle feedback for $N\ge5$ and a grid-extracted policy for $N=3$; row $c=0.9$: grid-extracted policies. Values are rounded down and are lower bounds on the gain of the best adaptive equatorial protocol. The Chernoff parameters at which they are attained are in the data package.}
\label{tab:odd}
\begin{tabular}{lcccccc}
\toprule
$N$ & 3 & 5 & 7 & 9 & 11 & 13\\
\midrule
$c=1$ & 2.086 & 2.124 & 1.731 & 1.507 & 1.388 & 1.315\\
$c=0.9$ & 1.201 & 1.090 & 1.042 & 1.022 & 1.012 & 1.007\\
\bottomrule
\end{tabular}
\end{table}

\begin{figure}[t]
\centering
\includegraphics[width=\textwidth]{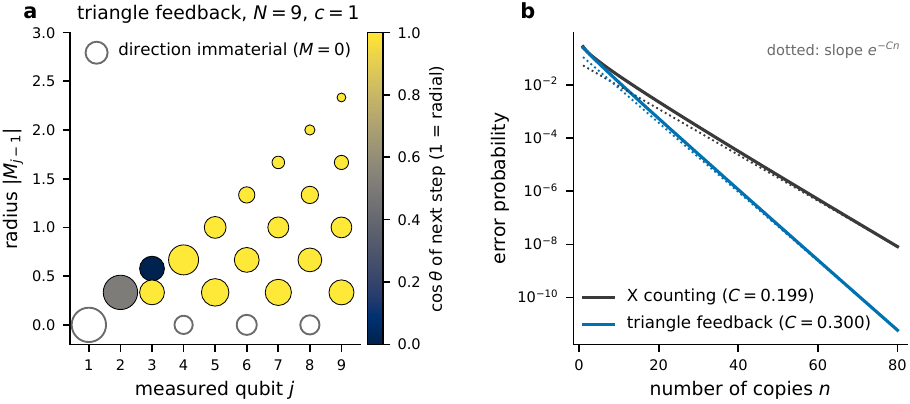}
\caption{Triangle feedback at odd $N$ ($N=9$, $c=1$). (a) States visited by the policy: radius $|M_{j-1}|$ before qubit $j$ is measured, colored by the cosine of the angle between the next step and $M_{j-1}$ (1 for a radial step). Marker area increases with the probability of the state under any incoherent state. Open circles: states where the direction does not matter ($M=0$, including the first qubit). (b) Bayesian error probability with equal priors after $n$ copies for $X$ counting and for triangle feedback, by exact summation over outcome counts. Dotted lines have slopes $e^{-Cn}$ with the exponents of Table~\ref{tab:odd} and Fig.~\ref{fig:finite}.}
\label{fig:policy}
\end{figure}

Figure~\ref{fig:policy}a shows the states visited by triangle feedback for $N=9$ and $c=1$; its exponent, $0.2999$, exceeds that of the policy extracted from the grid ($0.2948$), whose steps are close to these but not exactly at $60^\circ$ and $90^\circ$. Figure~\ref{fig:policy}b shows the Bayesian error probability of the likelihood-ratio test after $n$ copies, computed by exact summation over the outcome counts. The curves approach slopes set by the exponents $0.199$ and $0.300$; at $n=40$ the error is $3.25\times10^{-5}$ for $X$ counting and $1.16\times10^{-6}$ for triangle feedback.

\section{Asymmetric readout and sign feedback}
\label{sec:asym}

Readout errors are rarely symmetric. In superconducting qubits, relaxation during the measurement turns $\ket1$ into a $0$ outcome more often than the reverse \cite{Krantz2019,BuguPRApplied2026,BuguExact2026,BuguTransmon2026}. With readout errors $P(1|0)=e_{01}\ne P(0|1)=e_{10}$ on the reported bit, the null distribution is still the same for every incoherent state: each reported bit is $0$ with probability $q_0=(1-e_{01}+e_{10})/2$, independently. The likelihood ratio becomes
\begin{equation}
L=1-c+\frac cN\big(N-V+|A|^2\big),\qquad A=\sum_j r(x_j)\,e^{-i\phi_j},\qquad V=\sum_j r(x_j)^2,
\end{equation}
with $r_0=(1-e_{01}-e_{10})/(1-e_{01}+e_{10})$ and $r_1=-(1-e_{01}-e_{10})/(1+e_{01}-e_{10})$. Because $V$ is random, the argument of Sec.~\ref{sec:main} does not apply at finite $N$, and the explicit example below shows that radial steps are then not optimal. Among protocols that measure each qubit along $+X$ or $-X$, the recursion on the exact discrete state $(n_1,k_0,k_1)$ is finite, and its optimum coincides, to $7\times10^{-15}$ in every case we computed ($N\le64$, five readout settings, $c\in\{0.73,1\}$), with the sign rule
\begin{equation}
\phi_{j+1}=0\ \text{if}\ \operatorname{sgn}(A_j)=-\operatorname{sgn}\E_0[r^3],\qquad \phi_{j+1}=\pi\ \text{otherwise},
\end{equation}
with ${\rm sgn}(0)=1$. For $e_{10}>e_{01}$ this means measuring along $+X$ when the running sum $A_j$ is nonnegative and along $-X$ when it is negative. The optimization over $s$ in this comparison is a grid search, so the agreement is numerical. The sign rule is not optimal among all equatorial protocols: at $(e_{01},e_{10})=(0,0.08)$, $N=8$ and $c=1$ a policy with non-collinear steps reaches $0.138898$ against $0.138764$, a difference of $0.1\%$.

\begin{figure}[t]
\centering
\includegraphics[width=0.55\textwidth]{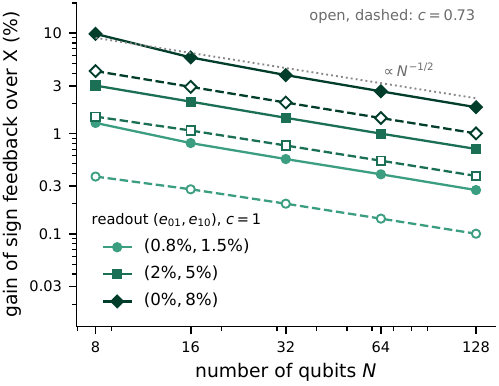}
\caption{Gain of the sign-feedback rule over $X$-basis counting, $100(C_{\rm sign}/C_X-1)$, for three readout-error pairs $(e_{01},e_{10})$. Filled symbols and solid lines: $c=1$; open symbols and dashed lines: $c=0.73$. Swapping $e_{01}$ and $e_{10}$ gives the same values with the rule's orientation reversed. Dotted line: $N^{-1/2}$ for reference.}
\label{fig:sign}
\end{figure}

Figure~\ref{fig:sign} shows the gain of the sign rule over $X$ counting. For an illustrative asymmetric readout setting, $(0.8\%,1.5\%)$, the gain at $c=1$ is $1.3\%$ at $N=8$ and $0.27\%$ at $N=128$. For $(0\%,8\%)$ it is $9.9\%$ and $1.8\%$. Over this range the gain decreases roughly as $N^{-1/2}$, consistent with $V/N$ concentrating. The rule needs real feedforward: measuring along $-X$ must change which eigenstate is mapped to the detector outcome with the smaller error, for example by a conditional virtual $Z$ rotation \cite{McKay2017} before the final basis rotation, as available with mid-circuit measurement and feedforward \cite{Corcoles2021,Baumer2024,MidCircuit2026,BuguReset2026}. Relabeling the reported bit after the measurement is classical post-processing and does not change the exponent.

\section{Beyond the equator, and the collective limit}
\label{sec:beyond}

Measurements outside the equator lose the universal null of Proposition~\ref{prop:rep}: an incoherent state's outcome distribution then depends on where its excitations are. For a common tilt $\theta$ on all qubits, and counts of the outcomes, the null family reduces to distributions over the excitation number. We combined such tilted counts with $Z$-basis counts on a fixed fraction $f$ of the copies; the $Z$ record constrains the excitation number of the null state. The worst-case exponent of this family is $\max_\lambda\min_w[-(1-f)\ln A_T(\lambda,w)-f\ln A_Z(\lambda,w)]$, where $w$ ranges over excitation-number distributions and $A_T$, $A_Z$ are the Bhattacharyya-type affinities of the two blocks; Appendix~\ref{app:composite} shows that one test attains it uniformly over the unknown null. For the reported settings the inner minimum is certified by matching lower and upper bounds; the outer optimization over $\theta$, $f$ and $\lambda$ is a scan.

\begin{figure}[t]
\centering
\includegraphics[width=\textwidth]{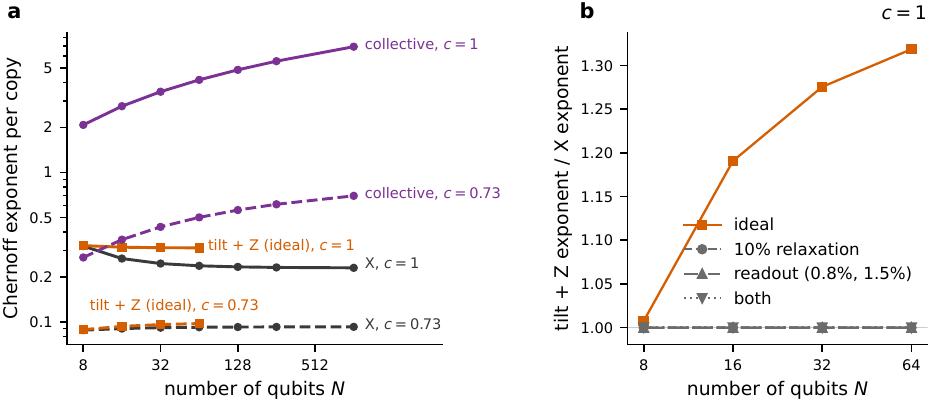}
\caption{(a) Exponents of the collective bound $C_{\rm glob}$, of $X$-basis counting and of the best tilted protocol with a $Z$ record (ideal hardware), for $c=1$ (solid) and $c=0.73$ (dashed). (b) Best tilted exponent divided by the $X$-count exponent at $c=1$ for ideal hardware, $10\%$ amplitude damping, readout errors $(0.8\%,1.5\%)$, and both. Values within $2\times10^{-5}$ of one reflect the coarser Chernoff-parameter grid of the scan.}
\label{fig:collective}
\end{figure}

In the ideal case ($c=1$, no relaxation, perfect readout) the best tilted protocol beats $X$ counting by factors $1.008$, $1.191$, $1.276$ and $1.319$ at $N=8$, $16$, $32$ and $64$ (Fig.~\ref{fig:collective}b), and by up to $1.058$ at $c=0.73$. With $10\%$ amplitude damping, with readout errors $(0.8\%,1.5\%)$, or with both, the scan found no setting better than $X$ counting at any $N$ or $c$ tested.

Any measurement on $\rho_1$, including collective ones, does no better against the incoherent family than against $D_1$ alone. Since $D_1$ commutes with $\rho_1$, the quantum Chernoff exponent \cite{Audenaert2007,NussbaumSzkola2009} for this pair is the classical one,
\begin{equation}
C_{\rm glob}=-\ln\min_{0\le s\le1}\frac1N\big[(Nc+1-c)^s+(N-1)(1-c)^s\big],
\end{equation}
which equals $\ln N$ at $c=1$. The single-copy measurement $\{\ket{W_N}\bra{W_N},\mathbb 1-\ket{W_N}\bra{W_N}\}$ attains this value against every incoherent state at once (Appendix~\ref{app:proof}). Figure~\ref{fig:collective}a compares the exponents. At $c=1$ the ratio $C_{\rm glob}/C_X$ is $17.5$ at $N=64$ and $30.1$ at $N=1024$, and it grows without bound. For $c<1$ it tends to the constant $-\ln(1-c)/C_{X,\infty}(c)$, which is $14.1$ for $c=0.73$ and $14.9$ for $c=0.9$. Against the best single-qubit protocol we found (ideal, tilted, $N=64$, $c=1$) the ratio is at most $13.3$.

\section{Discussion}
\label{sec:discussion}

For single-qubit measurements in equatorial bases, the anonymous $X$-count protocol of Ref.~\cite{BuguAQE} is asymptotically optimal even when the experimenter keeps the full outcome record and uses feedforward. The mechanism is the concavity in Lemma~\ref{lem:concave}: steering the walk sideways adds a fixed amount to $|M|^2$ and removes the spread that makes $\E[L^s]$ small. The finite-$N$ exceptions are of two kinds. Odd $N$ near $c=1$ allows feedback to reach $M=0$, which $X$ counting cannot do, and asymmetric readout makes the step length depend on the outcome, which sign feedback exploits. Both effects shrink as $N$ grows, and for the illustrative readout setting studied here the sign-feedback gain falls to a few tenths of a percent at $N=128$. The same $X$-count histogram also bounds the amount of coherence. With $K$ the number of $+1$ outcomes, $(2K-N)^2=N+2\sum_{i<j}X_iX_j$, and $\sum_{i<j}X_iX_j$ has zero diagonal and off-diagonal entries $0$ or $1$ in the computational basis, so $C_{l_1}(\rho)\ge\frac12\big|\E_\rho[(2K-N)^2]-N\big|$ for every $N$-qubit state $\rho$ \cite{Zhang2018}. For $\rho_1$ the bound is tight and equals $c(N-1)$, so the data used for certification also give a model-independent lower bound on the $l_1$-norm of coherence.

The test certifies coherence, not entanglement: an incoherent null excludes all states diagonal in the computational basis but not separable states with local coherence. It assumes one projective measurement per qubit and independent copies with fixed $c$. Several questions remain open. We do not have a finite-$N$ proof that radial steps are optimal for even $N$, a closed form for the sign-feedback gain, or a characterization of the best protocol outside the equator. At $c=1$ the optimal adaptive equatorial exponent stays bounded, while the collective benchmark grows as $\ln N$. Whether unrestricted single-qubit protocols can approach that benchmark remains open. Quantum memory across copies, which helps in other learning tasks \cite{Chen2021,Huang2022,Memory2025}, is a further resource outside our model.

\section*{Acknowledgments}
The author thanks Da-Jian Zhang for pointing out the coherence bound from the second moment of the $X$-count histogram.

\section*{CRediT authorship contribution statement}
\textbf{Sinan Bugu:} Conceptualization, Methodology, Software, Formal analysis, Investigation, Visualization, Writing -- original draft, Writing -- review \& editing.

\section*{Declaration of competing interest}
The author declares no known competing financial interests or personal relationships that could have appeared to influence the work reported in this paper.

\section*{Funding}
This research did not receive any specific grant from funding agencies in the public, commercial, or not-for-profit sectors.

\appendix

\bibliographystyle{unsrt}
\bibliography{refs}
\end{document}